\documentclass[11pt]{amsart}
\usepackage[T1]{fontenc}
\usepackage{lmodern}
\usepackage[margin=1.1in]{geometry}
\usepackage{amssymb,array}
\usepackage[hidelinks]{hyperref}
\newtheorem{theorem}{Theorem}
\newtheorem{proposition}[theorem]{Proposition}
\newtheorem{lemma}[theorem]{Lemma}
\newtheorem{corollary}[theorem]{Corollary}
\theoremstyle{definition}

\newcommand{\F}{\mathbb F}
\newcommand{\PG}{\operatorname{PG}}
\newcommand{\wt}{\operatorname{wt}}
\newcommand{\vp}{\nu_p}
\newcommand{\SA}{\mathcal D_{\mathrm A}}
\newcommand{\SG}{\mathcal D_{\mathrm G}}
\newcommand{\Spec}{\mathcal D}
\newcommand{\ceil}[1]{\left\lceil #1\right\rceil}
\newcommand{\floor}[1]{\left\lfloor #1\right\rfloor}
\newcommand{\intset}[1]{\{0,\ldots,#1\}}

\newcommand{\A}{\mathcal A}
\newcommand{\G}{\mathcal G}

\newcommand{\Tr}{\operatorname{Tr}}

\makeatletter
\let\originalsettitle\@settitle
\renewcommand{\@settitle}{%
  \begingroup
  \let\uppercasenonmath\@gobble
  \originalsettitle
  \endgroup}
\makeatother

\title[Minihyper Denominators And Attainable Divisibility Defects]{\Large Minihyper Denominators and Attainable Divisibility Defects of Griesmer and AntiGriesmer Codes}
\author{Guanghui Zhang}
\address{School of Mathematics and Physics, Suqian University,
Suqian, Jiangsu 223800, China}
\email{zghui@squ.edu.cn}
\author{Shuhua Liang}
\address{School of Economics and Management, Suqian University,
Suqian, Jiangsu 223800, China}
\email{22125@squ.edu.cn}


\begin{document}

\begin{abstract}
Let $q=p^f$ with $p$ prime and let $\ell\ge2$. Give the hyperplanes of
$\PG(\ell,q)$ nonnegative rational weights such that the sum through
each point is an integer and some point has sum zero. For every
prescribed least common denominator $c\mid q^{\ell-1}$, we prove that
the smallest positive integer that can occur as the total weight is
$\lfloor q-q/c\rfloor+1$. This answers the sharpness question of
Landjev and Vandendriessche for proper minihypers. For $1<c<q$ the
construction uses the trace pairing in the dual affine plane.

Codeword weights count generator columns outside hyperplanes. We use
this correspondence to determine the divisibility defects of Griesmer
and full-length AntiGriesmer codes over $\F_q$. Let $e$ be the
$p$-adic valuation of the minimum distance or diameter, respectively,
and let $p^s$ be the largest power of $p$ dividing every codeword
weight. In dimension $k$, the attainable defects $e-s$ at
fixed $e$ are exactly $0,\ldots,\min(e,f-1)$ if $e<f(k-1)$, and zero
otherwise. Below this threshold we give explicit progressions of
parameter triples, each triple admitting every defect in the interval. In dimension
three we determine the defect spectrum at every diameter and at every
sufficiently large minimum distance. At diameter $qx$, $2\le x<q$,
the projective realizations are precisely the complements of maximal
arcs of degree $q+1-x$ in $\PG(2,q)$.
\end{abstract}

\maketitle

\section{Introduction}\label{sec:intro}
Take $x$ lines in the projective plane $\PG(2,q)$, allowing repetition,
where $q=p^f$ and $p$ is prime. Their sum is a multiset of $x(q+1)$
points. A line $L$ chosen $m_L$ times meets this multiset in
$x+qm_L$ points, counted with multiplicity. Now suppose that a point
multiset $M$ has the same size and meets every line in at least $x$
points. Writing $M(L)$ for its multiplicity on $L$, the same formula
recovers the coefficient $\rho_L=(M(L)-x)/q$ in the unique expression
of $M$ as a nonnegative rational sum of lines \cite{ls,lv}.
How small can $x$ be when the least common denominator of the
coefficients $\rho_L$ is prescribed?

In $\PG(\ell,q)$, put $v_i=(q^i-1)/(q-1)$. A hyperplane has $v_\ell$
points and two distinct hyperplanes meet in $v_{\ell-1}$ points.
An $(xv_\ell,xv_{\ell-1})$-minihyper is a multiset of size $xv_\ell$
meeting every hyperplane in at least $xv_{\ell-1}$ points. It is
\emph{proper} if it misses a point. Landjev and Vandendriessche proved
that the rational hyperplane representation is unique and that its
least common denominator $c$ divides $q^{\ell-1}$. For a proper
minihyper they obtained $x>q-q/c$ \cite[Ths.~2.3 and 2.5 and
Cor.~3.4]{lv}. They attained the bound for $c=p^j$ when $j\mid f$
and asked whether it is sharp for every admissible $c$
\cite[Cor.~4.6 and Open Problem~4.7]{lv}. The following theorem
answers this question.

\begin{theorem}\label{th:den}
Let $\ell\ge2$ and $0\le j\le(\ell-1)f$. Among proper
$(xv_\ell,xv_{\ell-1})$-minihypers in $\PG(\ell,q)$ of denominator
$c=p^j$, the least positive integer $x$ is
\begin{equation}\label{eq:threshold}
 x_{\min}(p^j)=\left\lfloor q-\frac{q}{p^j}\right\rfloor+1
 =\begin{cases}
 q-p^{f-j}+1,&0\le j<f,\\
 q,&f\le j\le(\ell-1)f .
 \end{cases}
\end{equation}
Every integer $x$ with $x_{\min}(p^j)\le x\le q$ is attained.
\end{theorem}

For $1\le j<f$, the construction starts in the dual affine plane.
Choose an $(f-j+1)$-dimensional $\F_p$-subspace $X$ of $\F_q$ and
let $W$ be the orthogonal complement of $\{(z,z^p):z\in X\}$ under
the trace pairing. The nonempty intersections of $W$ with affine lines
have size $p^{j-1}$ or $p^j$, according to the direction. Giving the
points of $W$ weight one and assigning weights at infinity makes every
projective line sum divisible by $p^j$. After division by $p^j$,
duality gives integral point multiplicities and a line coefficient
$1/p^j$ in the primal plane. This attains
$x=q-p^{f-j}+1$ even in odd characteristic when $j\nmid f$, beyond
the range of the subfield construction in \cite[Th.~4.4]{lv}.
Taking cones preserves these coefficients in higher dimensions. For
$j\ge f$, a prime-field subspace of the dual affine space gives $x=q$.

\subsection{Hyperplane intersections and weight divisibility}
The number of points outside a hyperplane relates this denominator
problem to the divisibility of codeword weights. The columns of a
generator matrix of a full-length $k$-dimensional linear code $C$
form a spanning multiset $N$ in $\PG(k-1,q)$, with proportional
columns counted at the same point. Here full length means that each
coordinate is nonzero in some codeword. A nonzero linear form with
kernel $H$ gives a word of weight $w_H=|N|-N(H)$. The least and
greatest of these weights are the minimum distance $d(C)$ and the
diameter $\delta(C)$. In the length bounds \eqref{eq:bounds}, equality
in the lower bound at prescribed minimum distance defines a Griesmer
code. Equality in the upper bound at prescribed diameter defines a
full-length AntiGriesmer code.

Write $u=d(C)$ or $u=\delta(C)$ in the respective classes, let
$e=\vp(u)$, and let $p^{s(C)}$ be the largest power of $p$ dividing
every weight. We call $e-s(C)$ the \emph{divisibility defect}, using
the terminology of Deng, Huang, and Xiang for Griesmer codes
\cite[Sec.~6]{DHX}. To see where a
denominator enters, consider an AntiGriesmer code of dimension $k\ge3$
and diameter $\delta=rq^{k-1}+xq^{k-2}$ with $r\ge0$ and $1\le x<q$.
Removing $r$ copies of every projective point from $N$ leaves an
$(xv_{k-1},xv_{k-2})$-minihyper. Its hyperplane coefficients satisfy
\begin{equation}\label{eq:recover}
 \rho_H=\frac{\delta-w_H}{q^{k-2}} .
\end{equation}
If their least common denominator is $p^j>1$, some $p^j\rho_H$ is
prime to $p$. Hence $s(C)=f(k-2)-j$ and the defect is $\vp(x)+j$.
Thus the least size of a minihyper with a given denominator determines
where a defect first occurs. Fix $e=f(k-2)+t$ with $0\le t\le f-2$. For
$1\le j\le f-1-t$, the least diameter of valuation $e$ at which
defect $t+j$ occurs is
\begin{equation}\label{eq:firstintro}
 \delta_{\min}=q^{k-2}\bigl(q-p^{f-j}+p^t\bigr)
\end{equation}
by Corollary~\ref{cor:first}.

For example, in $\PG(2,27)$ the first $x$ admitting denominator nine
is $25$. The corresponding code has length $700$ and diameter $675$.
At these parameters, coefficients $1$ and $24$ on two distinct lines
give defect zero. Adding six copies of a line to a denominator-three
example at $x=19$ gives defect one. The trace construction gives
defect two. Every realization requires a repeated point. Indeed, the
complement of a point set realizing these parameters would be a
maximal arc of degree $27+1-25=3$, which is impossible in odd order
(Theorem~\ref{th:projectiveplane} and \cite{BBM}). For the trace
family, the same incidence counts give the complete weight distribution
and the least number of simplex copies needed to complement the point
multiset (Proposition~\ref{prop:tracefamily} and
Corollary~\ref{cor:tracecomplement}).

\subsection{Attainability at a fixed valuation}
For Griesmer codes, Ward's divisibility conjecture \cite[Conj.~10]{Ward01},
proved in \cite[Th.~1.1]{ZhangWard} and \cite[Th.~1.1]{DZWard},
gives $s(C)\ge\max(0,e-f+1)$. Which defects permitted by this
inequality actually occur in a given dimension? Write $\SG(q,k,e)$
and $\SA(q,k,e)$ for the sets of defects in the two classes when $q$,
$k$ and $e$ are fixed and the extremal weight $u$ may vary. For a
prescribed extremal weight, write $\G_{q,k}(d)$ and $\A_{q,k}(\delta)$
for the corresponding sets. An empty set means that no code with
those parameters exists.

\begin{theorem}\label{th:main}
Let $q=p^f$, where $p$ is prime and $f\ge1$. Fix integers $k\ge1$ and $e\ge0$.
\begin{enumerate}
\item[\textup{(i)}] The attainable defects are
\begin{equation}\label{eq:spectrum}
 \SG(q,k,e)=\SA(q,k,e)=
 \begin{cases}
 \intset{\min(e,f-1)},&e<f(k-1),\\
 \{0\},&e\ge f(k-1).
 \end{cases}
\end{equation}
\item[\textup{(ii)}] For $e=mf+t<f(k-1)$ with $0\le t<f$, put
$U=q^m(2q-p^t)$. Every defect in \eqref{eq:spectrum} occurs at each
AntiGriesmer diameter $rq^{k-1}+U$, $r\ge1$, and at each Griesmer
minimum distance $Rq^{k-1}-U$, $R\ge q-p^t+1$, for integer $r,R$.
At each displayed diameter or minimum distance the realizing codes
have the same length and dimension.
\end{enumerate}
\end{theorem}

In part~\textup{(ii)} one first chooses a single listed minimum distance
or diameter. Equality in the length bound then fixes the length, and the
codes with those same parameters realize every defect in the interval.
Other extremal weights of the same valuation can have a smaller spectrum.
For $q=p^f\ge3$ and $r\ge1$, for instance, the plane diameters
$rq^2-q$ and $rq^2+q$ have the same valuation $f$. The first realizes
all defects from $0$ to $f-1$, while the second admits a unique code
up to monomial equivalence (Corollary~\ref{cor:opposite}).

\subsection{From prescribed diameters to prescribed minimum distances}
Let $S_q(u)$ be the sum of the digits of the nonnegative integer $u$ in
base $q$. The next result identifies two spectra at prescribed extremal
weights. Its threshold depends on the residue $u$ modulo the simplex weight.

\begin{theorem}\label{th:stable}
Let $k\ge2$, $T=q^{k-1}$ and $1\le u<T$. For all integers $r\ge1$
and $R\ge S_q(u)$,
\begin{equation}\label{eq:stable}
 \G_{q,k}(RT-u)=\A_{q,k}(rT+u).
\end{equation}
\end{theorem}

The proof describes both classes by the same multisets of size $a_q(k,u)$,
where $a_q$ is the AntiGriesmer length in \eqref{eq:bounds}. Each point
in such a multiset has multiplicity at most $S_q(u)$. Once the complement
can accommodate every multiset, it preserves the entire spectrum.
The bound on $R$ suffices for all multisets at once. An individual defect
can occur earlier.

In dimension two, Theorems~\ref{th:line} and~\ref{th:griesmerline} give
the spectrum at every diameter and every minimum distance, including
short lengths. For $k\ge3$, Theorem~\ref{th:fixed} and
Proposition~\ref{prop:rigid} cover every diameter divisible by $q^{k-2}$,
and Theorem~\ref{th:lastdigit} treats all $\delta\ge q^{k-2}$ with
$q\nmid\delta$. In dimension three the remaining short diameters can be
handled directly. Thus Corollaries~\ref{cor:plane} and~\ref{cor:planeG} give
a complete answer at every plane diameter and an explicit answer at every
sufficiently large plane minimum distance.

\subsection{Related work}
Ward proved full divisibility over prime fields and treated the
quaternary case of his general conjecture
\cite{Ward98}, \cite[Conj.~10 and Th.~14]{Ward01}. Deng, Huang, and
Xiang obtained the lower bounds $\lfloor e/f\rfloor$ and
$\max(0,e-(f-1)(q-2))$ on $s(C)$
\cite[Ths.~1.13 and 1.14]{DHX}. Bouyukliev had already stated the
general bound and attributed a proof to a 2006 preprint of X.~Liu
\cite[Th.~26]{Bouyukliev}. We use the proofs given by Zhang
\cite{ZhangWard} and by Deng and Zhang \cite{DZWard}. The bound gives
the necessary inclusion in Theorem~\ref{th:main}. Part~\textup{(ii)}
realizes all the permitted exponents at the same parameters.

Simplex complementation goes back to Farrell's binary anticode
construction \cite{Farrell} and is related to Hamada's geometric
description of Griesmer codes \cite{Hamada}. Chen and Xie proved the
projective AntiGriesmer bound for $n<q^{k-1}$ \cite[Th.~2.2]{CX}.
Zhang, Chen, Lin, and Liu allowed repeated columns and removed the length
restriction \cite[Th.~1.1]{ZCLL}. Kiermaier and Kurz \cite{KK} and
Kurz \cite{Kurz24} studied complements of projective multisets.
Xie et al. computed weight distributions for geometric families of
few-weight codes \cite{XieEtAl}. Deng used repeated simplex
complements to transfer divisibility between the two extremal classes
\cite[Prop.~4.5 and Cor.~4.6]{DengGeneralized}. Xie, Chen, Ding, and
Li used complementation to determine subcode support weight
distributions for families of optimal codes \cite{XCDL}.
Kurz, Landjev, and Rousseva relate the multiplicity available for a
simplex complement to the construction of codes attaining generalized
Griesmer bounds \cite[Th.~3]{KLR}.

There is also an exact connection with Bouyukliev's stabilization
theorem for the number of inequivalent Griesmer codes
\cite[Ths.~23 and 30]{Bouyukliev}. For $T=q^{k-1}$,
$1\le u<T$ and $d_0=T-u$, the multiplier $h$ in his progression
$d_0+hT$ equals $R-1$ in Theorem~\ref{th:stable}. His constant is
\[
 L(k,d_0)=(q-1)g_q(k,d_0)-qd_0
         =qu-(q-1)a_q(k,u)-1=S_q(u)-1.
\]
The identities follow from \eqref{eq:reslengths} and \eqref{eq:digitcap}.
Thus $h\ge L(k,d_0)$ is the same numerical threshold as
$R\ge S_q(u)$. Theorem~\ref{th:stable} identifies the defect sets
on the Griesmer and AntiGriesmer sides at this threshold.

Table~\ref{tab:dencomparison} compares the constructions at the minimum
value of $x$ for a prescribed denominator. The case $p=2$ and $1\le j<f$ also
follows from Denniston's maximal arcs \cite{Denniston}. Give the points
of a degree-$c$ arc in the dual plane coefficient $1/c$, where $c=2^j$.
Every line meets the arc in zero or $c$ points, so the primal point
multiplicities are integral. The sum of the coefficients is
$((q+1)c-q)/c=q+1-q/c$, as required. The cone construction in the
proof of \cite[Th.~4.4]{lv} preserves the denominator in higher dimensions.
For $j\ge f$, affine subspaces in the dual space realize $x=q$.
For the projective coding problem, the relevant geometric input is
the existence theorem of Denniston \cite{Denniston} in even order
and the nonexistence theorem of Ball, Blokhuis, and Mazzocca
\cite{BBM} in odd order.

\begin{table}[!ht]
\centering\small
\caption{Constructions attaining the minimum $x$ for denominator $p^j$
in $\PG(\ell,q)$, where $q=p^f$.}\label{tab:dencomparison}
\begin{tabular}{@{}>{\raggedright\arraybackslash}p{0.24\linewidth}
                   >{\raggedright\arraybackslash}p{0.36\linewidth}
                   >{\raggedright\arraybackslash}p{0.31\linewidth}@{}}
\hline
Range & Earlier bound or construction & Realization in Theorem~\ref{th:den}\\ \hline
$1\le j<f$, $j\mid f$
& Subfield construction of R\'edei type \cite[Th.~4.4]{lv}
& Trace construction at $x=q-p^{f-j}+1$\\[3pt]
$p=2$, $1\le j<f$, $j\nmid f$
& Dual maximal arcs of degree $2^j$ \cite{Denniston}
& Trace construction at the same value of $x$\\[3pt]
$p$ odd, $1<j<f$, $j\nmid f$
& The lower bound of \cite[Cor.~3.4]{lv} gives $x\ge q-p^{f-j}+1$
& Trace construction attaining this bound\\[3pt]
$j=f$
& Attainment at $x=q$ in \cite[Cor.~4.6]{lv}
& Dual affine subspace at $x=q$\\[3pt]
$f<j\le(\ell-1)f$
& The lower bound of \cite[Cor.~3.4]{lv} gives $x\ge q$
& Dual affine subspace at $x=q$\\
\hline
\end{tabular}
\end{table}

Section~\ref{sec:transfer} proves the transfer theorem and develops the
projective description of the two classes. Section~\ref{sec:geometry}
proves the denominator threshold and determines the weights and column
multiplicities of the plane trace family. Section~\ref{sec:fixed} uses it to
determine the first diameter for prescribed defects and to prove
Theorem~\ref{th:main}. Section~\ref{sec:plane} computes the fixed-parameter
spectra in dimension three. Section~\ref{sec:even} determines when
projective columns realize the plane parameters and gives examples with
repeated columns. Appendix~\ref{app:repeat} treats weight divisors
coprime to the characteristic.

\section{Extremal lengths and projective constructions}\label{sec:transfer}
\subsection{Projective columns and complementary codes}

For a $k$-dimensional linear code of length $n$, the Griesmer bound \cite{Griesmer,SolomonStiffler} and, in the full-length case, the AntiGriesmer bound \cite{ZCLL} give
\begin{equation}\label{eq:bounds}
 g_q(k,d(C))\le n\le a_q(k,\delta(C)),\qquad
 g_q(k,d)=\sum_{i=0}^{k-1}\ceil{d/q^i},\quad
 a_q(k,u)=\sum_{i=0}^{k-1}\floor{u/q^i}.
\end{equation}
Griesmer codes attain the lower bound and have full length since puncturing a zero coordinate would violate the bound. Full-length codes attaining the upper bound are called AntiGriesmer codes.

For $a,b\in\mathbb Z\setminus\{0\}$ we use
$\vp(a/b)=\vp(a)-\vp(b)$ and put $\vp(0)=+\infty$. Thus, writing
$\wt(c)$ for the number of nonzero coordinates of $c$, we have
\[
 d(C)=\min_{c\ne0}\wt(c),\qquad
 \delta(C)=\max_{c\ne0}\wt(c),\qquad
 s(C)=\min_{c\ne0}\vp(\wt(c))
     =\vp\bigl(\gcd_{c\ne0}\wt(c)\bigr).
\]
In all three expressions $c$ ranges over $C$.

To express the two length bounds in the same coordinates, let
$\mathcal P_k=\PG(k-1,q)$ be the set of one-dimensional subspaces of
$\F_q^k$. Choose a column representative $g_P$ for each $P$.
Up to permuting and scaling coordinates, a full-length generator
matrix $G$ consists of $m(P)$ copies of $g_P$ for each $P$.
For $z\in\F_q^k\setminus\{0\}$ write
$H_z=\{P:zg_P=0\}$. For $k=1$, this kernel corresponds to the
empty projective hyperplane. With $M(S)=\sum_{P\in S}m(P)$,
\begin{equation}\label{eq:projective}
 n=M(\mathcal P_k),\qquad w_{H_z}=\wt(zG)=n-M(H_z),\qquad
 \operatorname{rank}G=k\ \Longleftrightarrow\ w_{H_z}>0\ \text{for every }z\ne0 .
\end{equation}
Indeed, $w_{H_z}=0$ is equivalent to $zG=0$. We call a code
\emph{projective} when each $m(P)\le1$.
The simplex code has $m(P)=1$ everywhere, so its nonzero weights all
equal $v_k-v_{k-1}=q^{k-1}$, with $v_0=0$ when $k=1$.
Each kernel hyperplane corresponds to $q-1$ messages, the nonzero
scalar multiples of any one defining linear form. We will use this count
to recover the weight frequencies.

Replacing the column multiset by its complement in $r$ copies of the
simplex reverses the ordering of the weights. The following identities
also describe what happens to equality in the two length bounds.

\begin{lemma}\label{lem:complement}
Let $C$ have dimension $k$ and be full length. For an integer
$r\ge\max_P m_C(P)$ suppose that the points of positive multiplicity
$r-m_C(P)$ span. They define a full-length code $D$ of dimension $k$.
With $Q=rq^{k-1}$ and compatible generator matrices,
\begin{align}
 n(D)&=rv_k-n(C), &
 \wt(xG_D)&=Q-\wt(xG_C)\quad(x\ne0),\label{eq:paired}\\
 d(D)&=Q-\delta(C), &
 g_q(k,Q-\delta(C))&=rv_k-a_q(k,\delta(C)).\label{eq:pairedlength}
\end{align}
Thus $C$ is AntiGriesmer if and only if $D$ is Griesmer.
The spanning assumption holds whenever $r>\max_P m_C(P)$.
\end{lemma}

\begin{proof}
Put $m_D(P)=r-m_C(P)$. The spanning hypothesis gives rank $k$
by \eqref{eq:projective}. Since $m_C(P)+m_D(P)=r$, summing over all
points and then over the points outside $H_z$ gives
\[
 n(C)+n(D)=rv_k,\qquad
 \wt(zG_C)+\wt(zG_D)=r(v_k-v_{k-1})=Q.
\]
The least weight of $D$ is therefore $Q-\max_{z\ne0}\wt(zG_C)$.
For $0\le i<k$ the number $Q/q^i$ is integral, giving
\[
 g_q(k,Q-\delta(C))
 =\sum_{i=0}^{k-1}\left(\frac{Q}{q^i}-\left\lfloor\frac{\delta(C)}{q^i}\right\rfloor\right)
 =rv_k-a_q(k,\delta(C)).
\]
Subtracting from $n(D)$ yields
$n(D)-g_q(k,d(D))=a_q(k,\delta(C))-n(C)$.
The two gaps vanish together. If $r>\max_P m_C(P)$, every projective
point occurs in $D$, which ensures spanning.
\end{proof}

For a fixed code the integer $r$ is free once it is large enough.
Choosing its $p$-part lets us preserve the extremal valuation and the
least valuation among all weights simultaneously.

\begin{proposition}\label{th:transfer}
For every prime power $q=p^f$, $k\ge1$ and $e\ge0$,
\[
 \SA(q,k,e)=\SG(q,k,e).
\]
More precisely, every code on either side has complements of infinitely
many lengths on the other side with the same dimension, extremal valuation
and common $p$-divisibility exponent.
\end{proposition}

\begin{proof}
Start from either code $E$, and let $u$ be its diameter on the AntiGriesmer
side or its minimum distance on the Griesmer side. Choose $r=p^N$ so that
$r>\max_P m_E(P)$ and $N+f(k-1)>e=\vp(u)$. Complementation is an
involution on the point multiplicities. Equations~\eqref{eq:paired}
and~\eqref{eq:pairedlength} therefore give a code on the opposite side
with extremal weight $Q-u$. Since $p^{e+1}\mid Q$ and $\vp(u)=e$,
$\vp(Q-u)=e$.

Write $s=s(E)\le e$. Every paired weight is divisible by $p^s$. Choose
a word of $E$ of weight $w$ with $\vp(w)=s$. For its paired word,
$Q-w\equiv-w\not\equiv0\pmod{p^{s+1}}$. The common exponent of the
complement is exactly $s$. Arbitrarily large $N$ give distinct lengths
by \eqref{eq:paired}.
\end{proof}

Write $\Spec(q,k,e)$ for the common defect set. For the complements chosen
in Proposition~\ref{th:transfer}, $\vp(Q)>e$ guarantees that $u$ and
$Q-u$ have the same valuation. The Griesmer lower bound on $s(C)$
therefore gives an upper bound on the defect in both classes.

\begin{corollary}\label{cor:bound}
Let $C$ be a full-length AntiGriesmer code over $\F_{p^f}$ of positive
dimension, and put $e=\vp(\delta(C))$. Every weight of $C$ is divisible by
$p^{\max(0,e-f+1)}$. Consequently
\begin{equation}\label{eq:upper}
 \Spec(q,k,e)\subseteq \intset{\min(e,f-1)}.
\end{equation}
\end{corollary}

\begin{proof}
The Griesmer divisibility theorem \cite[Th.~1.1]{ZhangWard},
\cite[Th.~1.1]{DZWard} gives $s(B)\ge\max(0,e-f+1)$ for a Griesmer code $B$ of extremal valuation $e$.
Proposition~\ref{th:transfer} supplies such a $B$ with $s(B)=s(C)$.
As the extremal weight occurs among the weights,
\[
 0\le e-s(C)\le e-\max(0,e-f+1)=\min(e,f-1).
\]
\end{proof}

The last bound does not involve $k$. The length equality supplies the
missing restriction when the diameter is divisible by the simplex weight.

\begin{proposition}\label{prop:rigid}
A full-length AntiGriesmer code of dimension $k$ has constant nonzero
weight if and only if $q^{k-1}\mid\delta$. In that case it is, up to
monomial equivalence, a $(\delta/q^{k-1})$-fold repeated simplex code.
In particular,
\begin{equation}\label{eq:rigid}
 e\ge f(k-1)\quad\Longrightarrow\quad \Spec(q,k,e)=\{0\}.
\end{equation}
\end{proposition}

\begin{proof}
Each nonzero column lies outside exactly $q^{k-1}$ projective message
hyperplanes. Summing \eqref{eq:projective} in the opposite order gives
\[
 \sum_H w_H=\sum_P m(P)\,\#\{H:P\notin H\}=nq^{k-1}.
\]
If $q^{k-1}\mid\delta$, evaluating the AntiGriesmer length removes
all floors and gives $n=\delta\sum_{i=0}^{k-1}q^{-i}
=\delta v_k/q^{k-1}$. Hence
$\sum_H(\delta-w_H)=v_k\delta-nq^{k-1}=0$. Each summand is
nonnegative, so $w_H=\delta$ for every $H$. Conversely, constant
weight yields $v_k\delta=nq^{k-1}$. Since $v_k=1+q+\cdots+q^{k-1}$
is coprime to $q$, this forces $q^{k-1}\mid\delta$.
Bonisoli's classification \cite{Bonisoli} gives a repeated simplex
code, and its weight gives the repetition factor $\delta/q^{k-1}$.

It remains to check that the asserted set is nonempty at every
$e\ge f(k-1)$. For any positive integer $z$ prime to $p$, let
$L=zp^{e-f(k-1)}$. The $L$-fold simplex has
$n=Lv_k=a_q(k,Lq^{k-1})$ and $\delta=Lq^{k-1}=zp^e$.
It has defect zero, and varying $z$ gives infinitely many lengths.
\end{proof}

\subsection{A common multiset for two prescribed extremal weights}
We now fix the residue $u$ as in Theorem~\ref{th:stable}. Subtracting
simplex columns can leave a multiset supported in a proper subspace.
It is important to retain these multisets, since adding back simplex
columns can give a full-rank code.

\begin{proof}[\normalfont\bfseries Proof of Theorem~\ref{th:stable}]
For each projective point $P$, restrict messages to the $(k-1)$-dimensional
space $\{z:zg_P=0\}$. Exactly the columns representing $P$ vanish
identically on this space. Deleting these coordinates gives a full-length
code of dimension $k-1$, since the original generator map is injective.
Its length is $n-m(P)$, its minimum distance is at least that of the
original code, and its diameter is at most that of the original code.
The two bounds in \eqref{eq:bounds} therefore yield
\begin{align}
 m(P)&\ge a_q(k,\delta)-a_q(k-1,\delta)=\floor{\delta/T}
       &&\text{for AntiGriesmer codes},\label{eq:shortA}\\
 m(P)&\le g_q(k,d)-g_q(k-1,d)=\ceil{d/T}
       &&\text{for Griesmer codes}.\label{eq:shortG}
\end{align}
The Griesmer inequality \eqref{eq:shortG} also appears as a bound on
proportional columns in \cite[Lem.~22]{Bouyukliev}. For shortening
and equality in the two generalized length bounds, see
\cite[Sec.~6]{DengGeneralized}.

Put $n_0=a_q(k,u)$. For a multiset $M$ on $\PG(k-1,q)$ write
$w_H(M)=|M|-M(H)$, and consider the family
\[
 \mathcal M_k(u)=
 \{M:\ M(P)\in\mathbb Z_{\ge0}\ \text{for all }P,\quad
             |M|=n_0,\quad \max_H w_H(M)=u\}.
\]
The floor and ceiling sums give
\begin{equation}\label{eq:reslengths}
 a_q(k,rT+u)=rv_k+n_0,\qquad
 g_q(k,RT-u)=Rv_k-n_0.
\end{equation}
If the diameter is $rT+u$, \eqref{eq:shortA} gives $m(P)\ge r$.
The multiset $M(P)=m(P)-r$ then has size $n_0$ and maximum outside
weight $u$. Conversely, for every $M\in\mathcal M_k(u)$ the columns
of multiplicities $r+M(P)$ span, since $r\ge1$, and have weights
$rT+w_H(M)$. They attain the length on the left of \eqref{eq:reslengths}.

For $d=RT-u$ and $R\ge1$, \eqref{eq:shortG} gives $m(P)\le R$.
Now $M(P)=R-m(P)$ has size $n_0$ and maximum outside weight $u$,
because the original weights are $RT-w_H(M)$. Conversely, any
$M\in\mathcal M_k(u)$ with $\max_P M(P)\le R$ gives nonnegative column
multiplicities $R-M(P)$. The least weight is $RT-u>0$, which gives
full rank even when some multiplicities vanish. The length on the
right of \eqref{eq:reslengths} gives Griesmer equality.

To bound the largest point multiplicity in the entire family, fix
$M\in\mathcal M_k(u)$ and a point $P$. Of the $q^{k-1}$ hyperplanes
avoiding $P$, exactly $(q-1)q^{k-2}$ also avoid a given point $P'\ne P$.
Indeed, normalize a defining linear form to take value one on $g_P$
and prescribe its nonzero value on the independent vector $g_{P'}$.
Double counting gives
\[
 \sum_{H:\,P\notin H}w_H(M)
 =q^{k-1}M(P)+(q-1)q^{k-2}(n_0-M(P))
 \le q^{k-1}u .
\]
Write $u=\sum_{i=0}^{k-2} b_iq^i$, where $0\le b_i<q$. Expanding the
floors shows that $n_0=\sum_i b_i v_{i+1}$, so
\begin{equation}\label{eq:digitcap}
 M(P)\le qu-(q-1)n_0
      =\sum_{i=0}^{k-2} b_i\bigl(q^{i+1}-(q-1)v_{i+1}\bigr)
      =S_q(u).
\end{equation}
Thus $R\ge S_q(u)$ admits every multiset in $\mathcal M_k(u)$.

Finally, put $e=\vp(u)$ and $s_M=\min_H\vp(w_H(M))$, with
$\vp(0)=+\infty$. Since weight $u$ occurs, $s_M\le e<f(k-1)=\vp(T)$.
For every $H$,
\[
 rT+w_H(M)\equiv w_H(M),\qquad
 RT-w_H(M)\equiv-w_H(M)\pmod{p^{e+1}}.
\]
In particular, each of the two codes obtained from $M$ has extremal
valuation $e$ and common exponent $s_M$. The two constructions exhaust
the respective classes, proving \eqref{eq:stable}.
\end{proof}

The bound \eqref{eq:digitcap} is attained within $\mathcal M_k(u)$ for
every $u$. Choose a flag $P=F_0\subset F_1\subset\cdots\subset F_{k-2}$
with $\dim F_i=i$, and take $b_i$ copies of each $F_i$. The total
multiplicity is $\sum_i b_i v_{i+1}=n_0$, and the multiplicity at $P$ is
$S_q(u)$. A hyperplane avoiding $P$ misses $q^i$ points of each $F_i$
and has outside weight $u$. Every other outside weight is at most $u$.
Thus the digit sum is the least capacity accommodating every multiset in
this representation. For comparison, take $q=8$, $k=2$ and $u=6$.
Then $S_8(u)=6$, but $R=2$ already gives both defects $0,1$ at
$d=2\cdot8-6=10$ by Theorem~\ref{th:griesmerline}.

\subsection{Embedding in a larger dimension}
Below the one-weight threshold we will construct examples first in a
dimension determined by $e$. To obtain the dimension prescribed in
Theorem~\ref{th:main}, we add simplex columns after embedding. These
columns restore full rank and shift every weight by the same integer.

\begin{lemma}\label{lem:embed}
Let $C$ be a full-length AntiGriesmer code of dimension $j$ and diameter
$u<q^j$. For every $k\ge j$ there are infinitely many full-length
AntiGriesmer codes of dimension $k$ with extremal valuation $\vp(u)$
and common exponent $s(C)$.
\end{lemma}

\begin{proof}
Embed the columns of $C$ in the first $j$ coordinates of $\F_q^k$,
and add $r\ge1$ copies of a $k$-dimensional simplex, with compatible
message coordinates. This is the addition of a uniform projective
multiset \cite[Sec.~3.5.1]{DS}. Write $T=rq^{k-1}$.
For $x\ne0$, let $x'$ be its first $j$ coordinates. The new weight is
$T+\wt(x'G_C)$. The columns span and the new diameter is $T+u$. As
$u<q^j$, all extra floor terms vanish, so $a_q(k,u)=a_q(j,u)$. Hence
\[
 a_q(k,T+u)=rv_k+a_q(k,u)=rv_k+n(C),
\]
which is the new length. For any $r$ divisible by $p^{\vp(u)+1}$ we have
$T\equiv0\pmod{p^{\vp(u)+1}}$. In particular
\[
 \vp(T+u)=\vp(u),\qquad
 \vp(T+w)=s(C)\quad\text{if }\vp(w)=s(C),
\]
since $s(C)\le\vp(u)$. Every new weight, including $T$ when $x'=0$,
is divisible by $p^{s(C)}$. Varying $r$ through these multiples
gives lengths $rv_k+n(C)$ with the required exponents.
\end{proof}

\section{Optimal blocking multisets with prescribed denominator}\label{sec:geometry}
Embedding takes care of the ambient dimension. We now construct the
multiplicities that determine the defect. In $\PG(\ell,q)$, let
$M(P)$ be the multiplicity of $P$ and $M(S)=\sum_{P\in S}M(P)$.
For $|M|=xv_\ell$ and $M(H)\ge xv_{\ell-1}$ for every hyperplane $H$,
the rational representation of \cite[Ths.~2.3 and 2.5]{lv} is
\begin{equation}\label{eq:coeff}
 M=\sum_H\rho_H\mathbf 1_H,\qquad
 \rho_H=\frac{M(H)-xv_{\ell-1}}{q^{\ell-1}}\ge0,\qquad
 \sum_H\rho_H=x .
\end{equation}
Here $\mathbf 1_H$ is the point indicator of $H$. To see the inversion
directly, fix $P$. There are $v_\ell$ hyperplanes through $P$ and
$v_{\ell-1}$ through both $P$ and any other point. Hence
\[
 \sum_{H\ni P}M(H)
 =v_\ell M(P)+v_{\ell-1}(|M|-M(P))
 =q^{\ell-1}M(P)+xv_\ell v_{\ell-1}.
\]
Subtracting $xv_\ell v_{\ell-1}$ and dividing by $q^{\ell-1}$
gives $\sum_{H\ni P}\rho_H=M(P)$. Summing this identity over $P$
gives $\sum_H\rho_H=|M|/v_\ell=x$. Conversely, intersecting
a rational sum of hyperplanes with $H$ gives
\begin{equation}\label{eq:intersect}
 M(H)=v_\ell\rho_H+v_{\ell-1}\sum_{K\ne H}\rho_K
     =xv_{\ell-1}+q^{\ell-1}\rho_H .
\end{equation}
This recovers each coefficient uniquely. In particular their least
common denominator divides $q^{\ell-1}$.

The plane case of this representation appears in \cite[Th.~5]{ls}, and its
connection with Griesmer codes in \cite{hw}. For a proper multiset,
Landjev and Vandendriessche proved $x>q-q/c$ for denominator $c$
\cite[Cor.~3.4]{lv}. We therefore need a construction at the first
integer above this bound. For $1<c<q$, it starts with a subspace in
the dual affine plane whose nonempty line intersections have two prescribed sizes.

\subsection{Direction counts in the affine plane}
Suppose $1\le j<f$ and put $a=f-j$. Choose an $(a+1)$-dimensional
$\F_p$-subspace $X\subseteq\F_q$. Take the orthogonal space of
$\{(z,z^p):z\in X\}$ under the pairing
$\langle(u,v),(z,z')\rangle=\Tr(uz+vz')$. Thus
\[
 W=\{(u,v)\in\F_q^2:\Tr(uz+vz^p)=0\text{ for all }z\in X\},
 \qquad \Tr=\Tr_{\F_q/\F_p}.
\]
The graph has $\F_p$-dimension $a+1$, since its projection onto $X$
is an isomorphism. Nondegeneracy of the trace pairing gives
\[
 \dim_{\F_p}W=2f-(a+1)=f+j-1,\qquad |W|=q p^{j-1}.
\]
We need the intersection sizes of $W$
with the affine lines in each of the $q+1$ directions.

\begin{lemma}\label{lem:directions}
Exactly $E=(p^{a+1}-1)/(p-1)$ directions have the property that each
line in the direction meets $W$ in zero or $p^j$ points. In each
of the remaining $N=q+1-E$ directions every line meets $W$ in
$p^{j-1}$ points.
\end{lemma}
\begin{proof}
For $D=\F_q(u,v)$ put $L_D(z)=uz+vz^p$ on $X$, with
$(u,v)\ne(0,0)$. Under the isomorphism
$\lambda\mapsto\lambda(u,v)$ from $\F_q$ onto $D$, the preimage
of $W\cap D$ is the orthogonal space of $L_D(X)$ under the trace
pairing. Thus
\[
 \dim_{\F_p}(W\cap D)
   =f-\dim_{\F_p} L_D(X)=j-1+\dim_{\F_p}\ker L_D .
\]
Each $z\in X\setminus\{0\}$ determines the unique direction
$D=\F_q(-z^{p-1},1)$ for which $L_D(z)=0$. For $z,z'\ne0$ in $X$, equality of their directions amounts to
$(z'/z)^{p-1}=1$, or $z'/z\in\F_p^*$. Each direction arising in this way accounts for $p-1$
nonzero elements of $X$. Thus exactly $(|X|-1)/(p-1)=E$ directions
have one-dimensional kernel, and the remaining directions have zero
kernel. This gives $|W\cap D|=p^j$ or $p^{j-1}$, respectively.

To pass from directions to affine lines, take $y\in W\cap(v+D)$
whenever this intersection is nonempty. Then
$W\cap(v+D)=y+(W\cap D)$. In a direction with zero kernel the
number of cosets meeting $W$ is $|W|/|W\cap D|=qp^{j-1}/p^{j-1}=q$,
the total number of lines in that direction.
\end{proof}

\subsection{Weights at infinity and exact denominators}
Projective duality turns an integral point-multiplicity condition into a
line-sum condition. We use the preceding lemma to complete the affine
weights at infinity so that every projective line sum is divisible by
$p^j$. Keeping a dual point of weight one will force the exact denominator.

\begin{proof}[\normalfont\bfseries Proof of Theorem~\ref{th:den}]
The bound $x>q-q/c$ gives the lower bound in \eqref{eq:threshold}.
For $c=1$ a single hyperplane attains $x=1$.

For $1\le j<f$ work in the dual projective plane and put $c=p^j$.
Give each affine point of $W$ weight $b(P)=1$ and every other
affine point weight zero. By Lemma~\ref{lem:directions}, the affine
line sums in the $E$ exceptional directions are already multiples
of $c$. Give their points at infinity weight zero. In each of the
other $N$ directions the affine line sum is $p^{j-1}$. Giving the
point at infinity weight $c-p^{j-1}=(p-1)p^{j-1}$ raises each such
line sum to $c$. The line at infinity has total weight
$N(p-1)p^{j-1}$, divisible by $c$ because $E\equiv1\pmod p$ and
$N=q+1-E\equiv0\pmod p$. Writing $b(L)=\sum_{P\in L}b(P)$, these counts give
\[
 b(L)\in\{0,c\}\ \text{for each completed affine line},\qquad
 b(L_\infty)=N(p-1)p^{j-1}\equiv0\pmod c .
\]
There are $qp^{j-1}$ affine points of weight one and $N$ nonzero
weights at infinity. Substituting $N=q+1-(p^{a+1}-1)/(p-1)$ yields
\begin{equation}\label{eq:mass}
 x_0=\frac{1}{c}\sum_P b(P)
     =\frac{q+(p-1)N}{p}=q-p^a+1 .
\end{equation}

For a dual point $P$ let $H_P$ denote its primal line, and set
$\rho_{H_P}=b(P)/c$. The multiplicity at each primal point is integral because it is the sum
of the weights on the corresponding dual line divided by $c$.
Since $W$ contains the origin, one of the coefficients is $1/c$.
Their least common denominator is therefore exactly $c$.
The total size of the primal multiset is $(q+1)x_0$. Counting its
points on a line gives $M(H_P)=x_0+q\rho_{H_P}$, and hence the
number of columns outside that line is
\begin{equation}\label{eq:traceweights}
 w_{H_P}=q x_0-p^a b(P).
\end{equation}

For $\ell>2$, choose a plane disjoint from an $(\ell-3)$-flat and
replace each line of the plane by its span with the flat. Retain its
coefficient and assign zero to all other hyperplanes. Write $V_0$ for the vertex flat, $\Pi$ for the plane and $\pi$ for
projection from $V_0$ onto $\Pi$. For every point $Y$ we obtain
\[
 M_{\rm cone}(Y)=
 \begin{cases}
 \sum_{L\subset\Pi}\rho_L=x_0,&Y\in V_0,\\
 \sum_{L\ni\pi(Y)}\rho_L=M_{\Pi}(\pi(Y)),&Y\notin V_0,
 \end{cases}
\]
where $L$ ranges over lines in $\Pi$. Different lines span different
hyperplanes with $V_0$, so the list of nonzero coefficients is preserved. This is the cone used in the proof of \cite[Th.~4.4]{lv}.

For $f\le j\le(\ell-1)f$, the required minimum is $x=q$.
Take an $\F_p$-subspace $V$ of dimension $f+j$ in the dual
affine space $\F_q^\ell$. Assign coefficient $1/p^j$ to the primal
hyperplanes dual to points of $V$ and zero to all others. For an affine hyperplane $A=\{v:\lambda(v)=d\}$,
the $\F_q$-linear form $\lambda$ restricts to an $\F_p$-linear
map $V\to\F_q$. Thus
\[
 \dim_{\F_p}\ker(\lambda|_V)\ge f+j-f=j,\qquad
 |A\cap V|\in\{0,\,p^{\dim_{\F_p}\ker(\lambda|_V)}\}.
\]
The hyperplane at infinity misses $V$, so every dual hyperplane sum
is divisible by $p^j$ before normalization. The normalized coefficients
give integral primal multiplicities, have sum $p^{f+j}/p^j=q$,
and have exact denominator $p^j$.

For all these constructions, \eqref{eq:intersect} gives the required
lower bound on every hyperplane intersection. Their total size is
$xv_\ell\le qv_\ell=v_{\ell+1}-1$. Some point $P$ is therefore
absent. Since $0=M(P)=\sum_{H\ni P}\rho_H$ with $\rho_H\ge0$, each
hyperplane through $P$ attains $M(H)=xv_{\ell-1}$.
Finally, adding $x-x_{\min}(c)$ copies of one hyperplane changes
one coefficient by an integer. This preserves the reduced denominator
of that coefficient and all other coefficients. For each $x\le q$
the same size argument guarantees properness.

\end{proof}

\subsection{Column multiplicities and weights of the trace construction}
A dual line sum gives the multiplicity of one primal point, whereas a
dual point weight gives the weight of a message by \eqref{eq:traceweights}.
For the plane construction at $x=x_0$, these two counts determine the
entire weight distribution and the maximum column multiplicity.

\begin{proposition}\label{prop:tracefamily}
Let $1\le j<f$, put $a=f-j$, and define
\[
 x_0=q-p^a+1,\qquad
 N=q+1-\frac{p^{a+1}-1}{p-1},\qquad
 \mu=(p-1)p^{f-1}-p^a+1.
\]
The plane trace construction in Theorem~\ref{th:den} gives a
full-length AntiGriesmer code $C_j$ of dimension three with
\begin{equation}\label{eq:traceparameters}
 n=(q+1)x_0,\qquad \delta=qx_0,\qquad
 d=qx_0-(p-1)p^{f-1},\qquad s(C_j)=f-j.
\end{equation}
There is a point $P_\infty$ with multiplicity $\mu$, and all other
point multiplicities belong to $\{0,1\}$. In particular,
$\max_Pm(P)=\mu$, the support has $n-\mu+1$ points, and $C_j$ is
projective if and only if $p=2$ and $j=1$.

Writing $W_{C_j}(z)=\sum_{c\in C_j}z^{\wt(c)}$, its weight
enumerator is
\begin{equation}\label{eq:traceenumerator}
\begin{split}
 W_{C_j}(z)=1+(q-1)\bigl(&qp^{j-1}z^{\delta-p^a}
       +Nz^{\delta-(p-1)p^{f-1}}\\
       &+(v_3-qp^{j-1}-N)z^\delta\bigr).
\end{split}
\end{equation}
When $p=2$ and $j=1$, the first two exponents coincide and their
coefficients are added. Otherwise the three displayed nonzero
weights are distinct.
\end{proposition}

\begin{proof}
In the dual plane, every completed affine line has weight zero or
$p^j$. Its corresponding primal point therefore has multiplicity
zero or one. The point $P_\infty$ dual to the line at infinity has
multiplicity
\[
 m(P_\infty)=\frac{N(p-1)p^{j-1}}{p^j}
 =\frac{(p-1)(q+1)-(p^{a+1}-1)}p
 =(p-1)p^{f-1}-p^a+1=\mu.
\]
Since $a\le f-1$,
\[
 \mu\ge(p-2)p^{f-1}+1\ge1.
\]
Equality $\mu=1$ is equivalent to
$p^{1-j}=p-1$, which holds exactly for $p=2$, $j=1$.
All points other than $P_\infty$ in the support occur once, giving
the asserted support size and projectivity criterion.

The dual affine points of $W$ have weight one, the $N$ selected
points at infinity have weight $(p-1)p^{j-1}$, and all remaining
dual points have weight zero. Formula~\eqref{eq:traceweights} gives
the exponents in \eqref{eq:traceenumerator}. The three classes of dual points have sizes $qp^{j-1}$, $N$, and
$v_3-qp^{j-1}-N$. Each point accounts for $q-1$ messages.
Positivity of the first two sizes follows from $|W|=qp^{j-1}>0$ and $\mu>0$, while
\[
 v_3-qp^{j-1}-N
 \ge q^2+q+1-q^2/p-q>0.
\]
Here $N\le q$ follows from $(p^{a+1}-1)/(p-1)\ge1$.
Since $(p-1)p^{f-1}\ge p^a$, the smallest displayed weight is
\[
 qx_0-(p-1)p^{f-1}=q(x_0-1)+q/p>0.
\]
Every nonzero message has positive weight, so the rank is three.
The largest weight is $\delta=qx_0<q^2$, and
\[
 a_q(3,\delta)=qx_0+x_0=n.
\]
Finally, $x_0\equiv1\pmod p$ and
\[
 \nu_p(\delta)=f,\qquad
 \nu_p(\delta-p^a)
 =\nu_p\bigl(p^a(p^jx_0-1)\bigr)=a.
\]
All weights are divisible by $p^a$, so $s(C_j)=a=f-j$.
\end{proof}

For $u=qx_0$, the digit sum in Theorem~\ref{th:stable} is $S_q(u)=x_0$.
Proposition~\ref{prop:tracefamily} gives the smaller threshold
$\mu=x_0-q/p$ for complementing the specific multiset of $C_j$.

\begin{corollary}\label{cor:tracecomplement}
With the notation of Proposition~\ref{prop:tracefamily}, the
complement of $C_j$ in $R$ plane simplices is a full-length Griesmer
code $D_{j,R}$ for every integer $R\ge\mu$. Its parameters and
common exponent are
\[
 n(D_{j,R})=Rv_3-(q+1)x_0,\quad
 d(D_{j,R})=Rq^2-qx_0,\quad s(D_{j,R})=f-j.
\]
Its minimum-distance valuation is $f$, and its defect is $j$.
The weight distribution is obtained from \eqref{eq:traceenumerator}
by replacing every positive weight $w$ with $Rq^2-w$.
The condition $R\ge\mu$ is necessary for nonnegative complementary
multiplicities for this column multiset.
\end{corollary}

\begin{proof}
The complementary multiplicities $R-m(P)$ are nonnegative exactly
when $R\ge\mu$. For such $R$, $R\ge1$ and $x_0<q$, so every
nonzero message has complementary weight at least
$Rq^2-qx_0>0$. Lemma~\ref{lem:complement} gives full rank, the
length formula, and the Griesmer equality. Moreover,
\[
 \nu_p(Rq^2-qx_0)=f+\nu_p(Rq-x_0)=f,
\]
because $x_0\equiv1\pmod p$. As $p^{2f}\mid Rq^2$ and
$s(C_j)=f-j<2f$, subtracting the original weights preserves their
least valuation. This proves the common-exponent assertion and the
distribution rule.
\end{proof}

\section{Defect spectra at prescribed extremal weights}\label{sec:fixed}
A prescribed diameter fixes the length $n=a_q(k,\delta)$, so existence
now requires a multiset of that size whose columns span. On the projective
line the entire multiset can be recovered up to a choice of nonnegative
increments. In higher dimension the role of those increments will be
played by the hyperplane coefficients in \eqref{eq:coeff}.
\subsection{Every diameter in dimension two}\label{sec:line}

\begin{theorem}\label{th:line}
Fix $q=p^f$ and $\delta\ge1$. Write $\delta=qu+b$ with $0\le b<q$.
The column multiplicities of a two-dimensional AntiGriesmer code of
diameter $\delta$ are precisely
\begin{equation}\label{eq:partition}
 m(P)=u+t_P\quad(P\in\PG(1,q)),\qquad t_P\ge0,\qquad \sum_P t_P=b,
\end{equation}
where the $t_P$ are integers and at least two points have $m(P)>0$.
For each such code,
\begin{equation}\label{eq:lineweights}
 \{\wt(c):c\ne0\}=\{\delta-t_P:P\in\PG(1,q)\},\qquad
 s(C)=\min\bigl(\vp(\delta),\min_P\vp(t_P)\bigr).
\end{equation}
The possible values of $s(C)$ at this diameter are given below, with
$e=\vp(\delta)$.
\[
\begin{array}{c|l}
\text{Condition} & \text{Attainable common exponents}\\ \hline
 b=0 & \{e\}\\
 b>0,\ u\ge1 & \{0,\ldots,e\}\\
 b>0,\ u=0 & \{s\in\mathbb Z:0\le s\le e,\ 2p^s\le b\}.
\end{array}
\]
In particular a two-dimensional AntiGriesmer code of diameter $\delta$
exists exactly when $\delta\ge2$.
\end{theorem}

\begin{proof}
There are $q+1$ points on the line, and a hyperplane is a single point.
Consequently $\delta=n-\min_P m(P)$. Equality in \eqref{eq:bounds}
gives $n=\delta+u=(q+1)u+b$. Hence $\min_P m(P)=u$, and subtracting
$u$ from all multiplicities gives \eqref{eq:partition}. Conversely, as
$b<q$, at least one $t_P$ vanishes. The assigned multiplicities have
minimum $u$ and sum $(q+1)u+b$, and the spanning condition gives rank two.
At a point with $t_P=0$ the weight is $\delta$. Thus subtracting this
weight from the other weights gives
\[
 \gcd_P\bigl(n-m(P)\bigr)=\gcd_P(\delta-t_P)
 =\gcd\bigl(\delta,(t_P)_P\bigr).
\]
Taking $\vp$ gives \eqref{eq:lineweights}.

For $b=0$ all the $t_P$ vanish. If $b>0$, then $\vp(b)=\vp(\delta)=e<f$.
For any $0\le s\le e$, give $b/p^s$ distinct points the increment $p^s$
and set the other increments to zero. There are enough points, since
$b/p^s\le b<q$. Their common exponent is $s$. When $u\ge1$ the
multiplicities span for every such assignment. When $u=0$, the assignment
spans precisely when it uses at least two points. Conversely, every
spanning assignment with common exponent $s$ in this last case has at
least two positive increments, each divisible by $p^s$. Thus $b\ge2p^s$
is also necessary. Taking $s=0$ proves the existence assertion for $u=0$.
\end{proof}

For example, a nonprojective two-weight code from \eqref{eq:partition}
has $q=4$, $\delta=6$ and multiplicities $2,2,1,1,1$. Its nonzero
weights are $5$ and $6$, so its defect is one. Replacing the increments
$1,1$ by the single increment $2$ produces a code of the same length,
dimension and diameter with weights $4$ and $6$, hence defect zero.
Both codes have dual distance two because each has a repeated column
and no zero column. Varying the number of unit increments gives the
largest defect over every extension field.

\begin{corollary}\label{cor:uniform}
Over $\F_{p^f}$ the largest divisibility defect, over all dimensions and
extremal valuations, is $f-1$ in each of the two classes. It already
occurs at $k=2$ and $e=f-1$.
\end{corollary}

\begin{proof}
The upper bound $e-s(C)\le f-1$ follows from \eqref{eq:upper}.
In Theorem~\ref{th:line} take $u=1$, $b=p^{f-1}$ and increment
$b$ distinct points by one. There are points of both increments zero
and one, since $1\le b<q$. Thus
\[
 \delta=q+p^{f-1}=p^{f-1}(p+1),\qquad
 \gcd(\delta,\delta-1)=1,\qquad e-s(C)=f-1.
\]
Proposition~\ref{th:transfer} supplies a Griesmer code with the same defect.
\end{proof}

\subsection{Every minimum distance in dimension two}
On the Griesmer side, the minimum distance prescribes the
\emph{largest} point multiplicity on the projective line. Measuring
each multiplicity downwards from this value gives a bounded partition.
The bound on its parts determines the spectrum at short lengths.

\begin{theorem}\label{th:griesmerline}
Let $q=p^f$, $d\ge1$, $e=\vp(d)$ and $A=\ceil{d/q}$. Among all
two-dimensional Griesmer codes over $\F_q$ with minimum distance $d$,
the possible common $p$-divisibility exponents are
\begin{equation}\label{eq:griesmerline}
 \{s(C)\}=
 \begin{cases}
 \{e\}, & q\mid d,\\
 \{s\in\mathbb Z:0\le s\le e,\ p^s\le A\},&q\nmid d .
 \end{cases}
\end{equation}
The attainable defects are $e-s$ for the listed exponents $s$.
\end{theorem}

\begin{proof}
The length is $n=g_q(2,d)=d+A$. A message whose kernel is the point
$P$ has weight $n-m(P)$, so $\max_Pm(P)=n-d=A$. For the $q+1$
points of $\PG(1,q)$ put $u_P=A-m(P)$ and $x=qA-d$. Then
\begin{equation}\label{eq:linecapacity}
 0\le u_P\le A,\qquad \sum_Pu_P=(q+1)A-n=x,\qquad
 w_P=d+u_P .
\end{equation}
By the definition of $A$, $0\le x<q$. Conversely, any assignment of
integers satisfying the two conditions on the $u_P$ in
\eqref{eq:linecapacity} gives nonnegative column multiplicities
$A-u_P$ of total size $d+A$. Since $x<q$, some $u_P$ is zero.
The weights $d+u_P$ therefore have minimum $d$. All are positive,
so the columns span and define a two-dimensional Griesmer code.

If $q\mid d$ then $x=0$, every $u_P$ is zero, and all weights are
$d$. Otherwise $0<x<q$ and $e<f$. Because weight $d$ occurs,
\[
 \gcd_P(w_P)=\gcd\bigl(d,(u_P)_P\bigr).
\]
For $s=s(C)$ this gives $s\le e$ and $p^s\mid u_P$ at every
point. At least one part is positive, so $p^s\le A$ by
\eqref{eq:linecapacity}. Conversely, suppose $0\le s\le e$ and
$p^s\le A$. Both $qA$ and $d$ are divisible by $p^s$, hence
$p^s\mid x$. Assign $u_P=p^s$ to $x/p^s$ distinct points and
$u_P=0$ elsewhere. There are enough points since $x<q$. The two
weights are $d$ and $d+p^s$, whose greatest common divisor is
$p^s$. This attains the indicated exponent.
\end{proof}

For the common-parameter progression in Theorem~\ref{th:main},
the capacity $A$ gives the first admissible multiplier exactly.

\begin{corollary}\label{cor:sharpR}
In dimension two, let $0\le t<f$ and write the minimum distance in
Theorem~\ref{th:main}\textup{(ii)} as $d_R=(R-2)q+p^t$.
The least integer $R$ for which all defects $0,\ldots,t$ occur at
$d_R$ is $p^t+1$.
\end{corollary}
\begin{proof}
The distance $d_R$ is positive exactly when $R\ge2$. For such $R$,
$q\nmid d_R$, $\vp(d_R)=t$ and $\ceil{d_R/q}=R-1$.
By \eqref{eq:griesmerline}, all exponents $0,\ldots,t$ occur if and
only if $p^t\le R-1$. This gives the stated least multiplier.
\end{proof}

\subsection{Diameters divisible by \texorpdfstring{$q^{k-2}$}{q to the power k minus two}}
In higher dimension, removing the simplex part of the columns converts the
length equality into a minihyper condition. The denominator in
\eqref{eq:coeff} then determines the common exponent for all nonintegral
representations.

\begin{theorem}\label{th:fixed}
Let $k\ge3$, $r\ge0$ and $1\le x<q$ be integers, and set
\[
 \delta=rq^{k-1}+xq^{k-2},\qquad
 t=\vp(x),\qquad J(x)=f-1-\lfloor\log_p(q-x)\rfloor .
\]
\begin{enumerate}
\item[\textup{(i)}] If $r\ge1$, the set of attainable defects is
\begin{equation}\label{eq:fixedset}
 \A_{q,k}(\delta)=\intset{t+J(x)} .
\end{equation}
\item[\textup{(ii)}] If $r=0$, the set is
\[
 \A_{q,k}(\delta)
 =\{t-i:0\le i\le t,\ x\ge2p^i\}
   \ \cup\ \{t+j:1\le j\le J(x)\},
\]
where $i,j$ are integers. The condition $x\ge2p^i$ is exactly the
spanning condition for the existence of an integral representation
with defect $t-i$.
\end{enumerate}
\end{theorem}

\begin{proof}
Put $Q=q^{k-2}$, so $\delta=(rq+x)Q$. Separating the leading
two digits in the floor sum gives
\[
 n=a_q(k,\delta)
   =r\sum_{i=0}^{k-1}q^{k-1-i}+x\sum_{i=0}^{k-2}q^{k-2-i}
   =rv_k+xv_{k-1}.
\]
By \eqref{eq:shortA}, every point has multiplicity at least
$\floor{\delta/q^{k-1}}=r$, also when $r=0$.
Let $M(P)=m(P)-r$. The $r$ simplices contribute $rq^{k-1}$ to
each weight, so $|M|=xv_{k-1}$ and for every $H$,
\[
 |M|-M(H)\le\delta-rq^{k-1}=xQ,\qquad
 M(H)\ge x(v_{k-1}-Q)=xv_{k-2}.
\]
Also $|M|<v_k$, so $M$ is proper. Conversely, given such a minihyper,
its coefficients satisfy \eqref{eq:intersect} with $\ell=k-1$, and
the weight after adding back $r$ simplices is
\begin{equation}\label{eq:coeffweight}
 w_H=rq^{k-1}+xv_{k-1}-(xv_{k-2}+Q\rho_H)=Q(rq+x-\rho_H).
\end{equation}
Choose a point $P$ absent from $M$. By \eqref{eq:coeff},
$0=M(P)=\sum_{H\ni P}\rho_H$, and each summand is nonnegative.
Every hyperplane through $P$ therefore gives weight $\delta$.
This proves that the maximum is attained, and \eqref{eq:recover} follows. The length is
already $a_q(k,\delta)$, leaving only the common exponent and the rank
to determine. If $r\ge1$, the simplex guarantees full rank.

Suppose first that the denominator is $c=p^j>1$. Write
$\rho_H=B_H/p^j$ with $B_H\in\mathbb Z_{\ge0}$. Exactness of the
denominator gives an $H_0$ with $p\nmid B_{H_0}$. For every $H$,
\[
 w_H=p^{f(k-2)-j}\bigl(p^j(rq+x)-B_H\bigr),\qquad
 p^j(rq+x)-B_{H_0}\equiv-B_{H_0}\not\equiv0\pmod p .
\]
Hence $s(C)=f(k-2)-j$. Also $t=\vp(x)<f$, so
$e=f(k-2)+\vp(rq+x)=f(k-2)+t$ and $e-s(C)=t+j$.
The range of $j$ follows directly from Theorem~\ref{th:den}. Since
$x<q$, one must have $j<f$, and then
\[
 x\ge x_{\min}(p^j)
 \ \Longleftrightarrow\ q-x<p^{f-j}
 \ \Longleftrightarrow\ j\le f-1-\lfloor\log_p(q-x)\rfloor=J(x).
\]
Since $\vp(q-x)=t$ and $1\le q-x<q$, we have
$t\le\lfloor\log_p(q-x)\rfloor\le f-1$. In particular,
$0\le J(x)\le f-1-t$.
These nonintegral examples also have full rank for $r=0$. Indeed,
$\sum_H\rho_H=x$ and $\rho_H\ge0$. If one coefficient equaled $x$,
all the rest would vanish and the denominator would be one.
Thus $w_H=Q(x-\rho_H)>0$ for every $H$.

It remains to consider $c=1$. Put
$i=\min_{\rho_H>0}\vp(\rho_H)$. Since $\sum_H\rho_H=x$,
$p^i\mid x$ and $i\le t$. Some coefficient is zero, so the common
divisor in \eqref{eq:coeffweight} satisfies
\[
 \gcd_H(rq+x-\rho_H)=\gcd\bigl(rq+x,(\rho_H)_H\bigr),\qquad
 s(C)=f(k-2)+\min(t,i)=f(k-2)+i.
\]
This gives defect $t-i$. For each $0\le i\le t$, give two distinct
hyperplanes coefficients $p^i$ and $x-p^i$, and set the others to zero.
The first coefficient has valuation $i$, and $x-p^i$ is a nonnegative
multiple of $p^i$. At $r=0$ a single supported hyperplane has rank
$k-1$, while two distinct hyperplanes span the ambient space.
When $r=0$, full rank therefore requires at least two positive
coefficients, each at least $p^i$, so $x\ge2p^i$. Conversely this
inequality makes both specified coefficients positive. When $r\ge1$,
the simplex already supplies the rank, even if $x=p^i$. Combining this case with
$1\le j\le J(x)$ gives both assertions.
\end{proof}

The preceding theorem fixes $x$ and varies the denominator. Reversing
these roles gives the first diameter at which a specified defect can occur
among codes of a given extremal valuation.

\begin{corollary}\label{cor:first}
Let $k\ge3$, $0\le t\le f-2$, and $1\le j\le f-1-t$. Among full-length
AntiGriesmer codes of dimension $k$ with extremal valuation $f(k-2)+t$,
the least diameter at which defect $t+j$ occurs is
\[
 \delta_{\min}=q^{k-2}\bigl(q-p^{f-j}+p^t\bigr).
\]
In particular, the first diameter attaining the maximal defect $f-1$
at this valuation is $q^{k-2}(q-(p-1)p^t)$.
\end{corollary}

\begin{proof}
Let $Q=q^{k-2}$. For a diameter below $qQ$ with valuation
$f(k-2)+t$, write $\delta=Qx$. Then $1\le x<q$ and $\vp(x)=t$.
Here $r=0$, and the integral case of Theorem~\ref{th:fixed} gives only
defects at most $t$. For $j\ge1$, the defect $t+j$ therefore occurs
exactly when $x>B$, where $B=q-p^{f-j}$. Since $f-j\ge t+1$,
\[
 B\equiv0\pmod{p^{t+1}},\qquad
 x_*=B+p^t=p^t(B/p^t+1),\qquad \vp(x_*)=t.
\]
There is no multiple of $p^t$ strictly between $B$ and $x_*$.
Moreover $x_*<q$ since $p^t<p^{f-j}$. Thus $Qx_*$ is attainable
and is smaller than every diameter at least $qQ$, proving global
minimality at the prescribed valuation. Substituting $j=f-1-t$
gives $p^{f-j}-p^t=(p-1)p^t$ and the final formula.
\end{proof}

\subsection{Proof of the valuation classification}
We now return to fixed $e$. The choice $x=q-p^t$ in the fixed-diameter
formula gives a base code for each possible defect. The same base code
will be used twice, first by adding simplices and then by taking a
complement inside repeated simplices.

\begin{proof}[\normalfont\bfseries Proof of Theorem~\ref{th:main}]
Corollary~\ref{cor:bound} gives the upper inclusion in
\eqref{eq:spectrum}. Proposition~\ref{prop:rigid} treats $e\ge f(k-1)$.
For $e=mf+t<f(k-1)$ with $0\le t<f$, put $b=m+2\le k$ and
$x=q-p^t$. We first realize each permitted defect by a multiset $B$
in dimension $b$ with
\[
 U=q^{b-1}+xq^{b-2},\qquad
 n(B)=a_q(b,U),\qquad \max_P m_B(P)\le1+x.
\]
If $m\ge1$, apply Theorem~\ref{th:fixed}\textup{(i)} with $k=b$ and
$r=1$. Now $x=p^t(p^{f-t}-1)$ and $q-x=p^t$, so $\vp(x)=t$ and
$J(x)=f-1-t$. Thus $\{0,\ldots,t+J(x)\}=\{0,\ldots,f-1\}$.
At each point the residual multiplicity is
$\sum_{H\ni P}\rho_H\le\sum_H\rho_H=x$, proving the bound $1+x$
after simplex addition. For $m=0$ we have $b=2$
and $U=q+x$. Theorem~\ref{th:line} gives baseline multiplicity one
and increments summing to $x$. The common exponents, and hence also
the defects, range from zero to $t=e$.

Embed $B$ in the first $b$ coordinates of $\F_q^k$. For a nonzero
message $z\in\F_q^k$ let $w(z)$ be its weight on these embedded
columns. Its maximum is $U$. If $k>b$, some such messages have
weight zero, and the positive weights are precisely those of $B$.
Here $U=q^{b-2}(q+x)<2q^{b-1}\le q^b$, so
$\lfloor U/q^i\rfloor=0$ for $i\ge b$ and $a_q(k,U)=a_q(b,U)$.
As in Lemma~\ref{lem:embed}, adding $r\ge1$ full simplices gives weights $rq^{k-1}+w(z)$,
diameter $rq^{k-1}+U$, and length
\[
 rv_k+a_q(k,U)=a_q(k,rq^{k-1}+U).
\]
The simplex columns ensure full rank.

For the Griesmer construction take the complement of the embedded
$B$ directly in $R$ copies of the $k$-dimensional simplex.
At each point its multiplicity is $R-m_B(P)\ge0$ whenever
$R\ge1+x=q-p^t+1$. The least weight over nonzero messages is
\[
 d=Rq^{k-1}-U>0,\qquad
 U<2q^{b-1}\le Rq^{k-1},
\]
because $x<q$, $b\le k$ and $R\ge2$. Thus the complement has
dimension $k$ even when a point has multiplicity zero. It is full
length, and its length satisfies
\[
 Rv_k-a_q(k,U)
 =\sum_{i=0}^{k-1}\left(Rq^{k-1-i}-\left\lfloor U/q^i\right\rfloor\right)
 =g_q(k,d).
\]
To verify preservation of the defect, note that
$U=q^m p^t(2p^{f-t}-1)$ has valuation $e=mf+t<f(k-1)$.
Let $s=s(B)$ and choose $z_0$ with $\vp(w(z_0))=s$. For either
family write its weight as $T+\varepsilon w(z)$, with
$(T,\varepsilon)=(rq^{k-1},1)$ or $(Rq^{k-1},-1)$. Then
\[
 T+\varepsilon U\equiv\varepsilon U\pmod{p^{e+1}},\qquad
 T+\varepsilon w(z_0)\equiv\varepsilon w(z_0)\pmod{p^{s+1}} .
\]
All weights are divisible by $p^s$ and the second congruence exhibits
one of exact valuation $s$. The first gives extremal valuation $e$.
The computed lengths depend only on the fixed extremal weight, $q$
and $k$, as asserted.

\end{proof}

\section{The last base-\texorpdfstring{$q$}{q} digit and the plane spectrum}\label{sec:plane}
\subsection{A nonzero last digit in arbitrary dimension}
Theorem~\ref{th:fixed} uses the denominator of a minihyper to control
the weights when $q^{k-2}$ divides the diameter. When the last base-$q$
digit is nonzero, two point multiplicities can instead prescribe the common
exponent. The higher digits determine the rest of the length. A single
hyperplane among their contributions suffices to obtain full rank.

\begin{theorem}\label{th:lastdigit}
Let $q=p^f$ and $k\ge3$. If $\delta\ge q^{k-2}$ and $q\nmid\delta$,
then the defect spectrum of full-length AntiGriesmer codes of dimension
$k$ and diameter $\delta$ is
\begin{equation}\label{eq:lastdigit}
 \A_{q,k}(\delta)=\intset{\vp(\delta)} .
\end{equation}
\end{theorem}
\begin{proof}
Write
\[
 \delta=rq^{k-1}+\sum_{i=1}^{k-2}a_iq^i+y,\qquad
 r\ge0,\quad 0\le a_i<q,\quad 1\le y<q.
\]
Then $e=\vp(\delta)=\vp(y)<f$. Since the diameter is a weight,
$0\le s(C)\le e$. Fix an integer $s$ in this range and put
$b=p^s$. Choose nested projective subspaces
$B=F_0\subset F_1\subset\cdots\subset F_{k-2}$ in $\PG(k-1,q)$,
where $\dim F_i=i$, and a point $P$ outside $F_{k-2}$.
Use $r$ copies of the full simplex and $a_i$ copies of the point
set of $F_i$ for each $i\ge1$. Add $b$ copies of $P$ and $y-b$
copies of $B$. These are nonnegative multiplicities because $b\mid y$.
Summing the floors in the digit expansion gives the length
\[
 n=rv_k+\sum_{i=1}^{k-2}a_i v_{i+1}+y=a_q(k,\delta).
\]
If $r\ge1$ the simplex spans. If $r=0$, the hypothesis
$\delta\ge q^{k-2}$ implies $a_{k-2}\ge1$. In that case the support
contains the hyperplane $F_{k-2}$ and the point $P$ outside it, so
again the rank is $k$.

For a message hyperplane $H$, the number of points of $F_i$ outside
$H$ is zero when $F_i\subseteq H$ and $q^i$ otherwise. Thus
\[
 w_H=rq^{k-1}
       +\sum_{i=1}^{k-2}a_iq^i\mathbf 1_{F_i\not\subseteq H}
       +b\mathbf 1_{P\notin H}
       +(y-b)\mathbf 1_{B\notin H}.
\]
Each term is divisible by $b$, and $w_H\le\delta$. Representatives of
$B$ and $P$ are linearly independent, so a linear form can take
prescribed values on them. Values $(1,1)$ give a hyperplane avoiding
both points. Since every $F_i$ contains $B$, its weight is $\delta$.
Values $(1,0)$ give a hyperplane through $P$ avoiding $B$, of weight
$\delta-b$. The diameter is therefore $\delta$, and
$\gcd(\delta,\delta-b)=b$ gives $s(C)=s$.
All exponents $0,\ldots,e$ occur, yielding \eqref{eq:lastdigit}.
\end{proof}

For example, in dimension four, \eqref{eq:lastdigit} applies to every
$\delta\ge q^2$ with $q\nmid\delta$, with no restrictions on the
coefficients of $q$ and $q^2$ in its base-$q$ expansion.

\subsection{Every prescribed diameter in dimension three}
For $k=3$ a nonzero last digit is covered by Theorem~\ref{th:lastdigit}
as soon as $\delta\ge q$. For $\delta<q$, the obstruction is the
number of points needed for the columns to span. An empty spectrum
in the following statement records that obstruction.

\begin{corollary}\label{cor:plane}
Write $\delta=rq^2+xq+y>0$, with $r\ge0$ and $0\le x,y<q$.
The following cases determine $\A_{q,3}(\delta)$.
\begin{enumerate}
\item If $y=x=0$, the set is $\{0\}$. If $y=0$ and $x>0$, use
Theorem~\ref{th:fixed}, including its $r=0$ clause.
\item Suppose $y>0$ and let $t=\vp(y)$. If $r+x>0$ the set is
$\intset{t}$. If $r=x=0$ it is
$\{t-i:0\le i\le t,\ y\ge3p^i\}$.
\end{enumerate}
\end{corollary}

\begin{proof}
If $y=0$, Proposition~\ref{prop:rigid} treats $x=0$, and
Theorem~\ref{th:fixed} treats $x>0$. If $y>0$ and $r+x>0$, then
$\delta\ge q$, $q\nmid\delta$, and \eqref{eq:lastdigit} gives
$\A_{q,3}(\delta)=\intset{\vp(y)}$.

Now suppose $r=x=0$, so $n=\delta=y<q$. For each supported $P$,
at most $y-1$ of the $q+1$ lines through $P$ contain another
supported point. Choose a remaining line, of weight $y-m(P)$.
For $i\le t$ we obtain
\[
 p^i\mid w_H\ \text{for all }H
 \quad\Longleftrightarrow\quad
 p^i\mid m(P)\ \text{for all }P.
\]
Indeed the chosen lines give necessity because $p^i\mid y$,
and $w_H=\sum_{P\notin H}m(P)$ gives sufficiency. Rank three requires
three noncollinear supported points, hence $y\ge3p^i$. If this
inequality holds, assign multiplicities $p^i,p^i,y-2p^i$ to the
vertices of a triangle. At most $y(q+1)<q^2+q+1$ lines meet its
support, so weight $y$ occurs. The two multiplicities $p^i$ force
common exponent exactly $i$. This proves the claimed set.
\end{proof}

Two nearby progressions illustrate how much the answer can change while
the valuation remains fixed.
\begin{corollary}\label{cor:opposite}
For $q=p^f\ge3$ and $r\ge1$,
\[
 \A_{q,3}(rq^2-q)=\intset{f-1},\qquad
 \A_{q,3}(rq^2+q)=\{0\}.
\]
At the larger diameter there is a single code up to monomial
equivalence. Its columns form $r$ plane simplices together with one line.
\end{corollary}
\begin{proof}
At $rq^2-q=(r-1)q^2+(q-1)q$ the nonzero digit is $x=q-1$, giving
$t=0$ and $J(x)=f-1$. For $r=1$ the integral case requires $x\ge2$,
which holds. At $rq^2+q$ the digit is $x=1$, giving $t=J(x)=0$.
The residual multiset has integral coefficients of sum one. Thus
$\rho_L=1$ for a single line $L$ and $\rho_H=0$ for $H\ne L$.
By \eqref{eq:coeff} the residual multiset consists of that line.
One can also apply Bose--Burton \cite{BB} to its support. The support
meets every line, so it has at least $q+1$ points. The total multiplicity
is $q+1$, forcing equality and multiplicity one on a line. The two
weights after simplex addition are $rq^2$ and $rq^2+q$. All lines are
projectively equivalent.
\end{proof}

For instance, at $q=8$ the diameters $56$ and $72$ both have valuation
three, but their defect sets are $\{0,1,2\}$ and $\{0\}$, respectively.

\subsection{Prescribed minimum distances in dimension three}
The plane spectrum in Corollary~\ref{cor:plane} gives a closed formula
on the Griesmer side after the first two base-$q$ digits of the
complementary diameter are specified.

\begin{corollary}\label{cor:planeG}
Let $0\le x,y<q$, put $u=xq+y$, and let $d=Rq^2-u$, where
$R\ge\max(1,x+y)$ is an integer. Then
\[
 \G_{q,3}(d)=
 \begin{cases}
 \{0\},&x=y=0,\\
 \intset{\vp(y)},&y>0,\\
 \intset{\vp(x)+f-1-\lfloor\log_p(q-x)\rfloor},&y=0,\ x>0 .
 \end{cases}
\]
In each nonzero residue class of $d$ modulo $q^2$ the formula applies
from the displayed bound on $R$ onward.
\end{corollary}

\begin{proof}
When $u=0$, $d=Rq^2$ and a repeated simplex realizes the parameters.
Every Griesmer code at this distance has defect zero by
Theorem~\ref{th:main}\textup{(i)}. For $u>0$ we have $S_q(u)=x+y$.
Apply Theorem~\ref{th:stable} with $r=1$ to get
$\G_{q,3}(d)=\A_{q,3}(q^2+xq+y)$. For $y>0$ use
Corollary~\ref{cor:plane}\textup{(2)}. For $y=0$ use
Theorem~\ref{th:fixed}\textup{(i)} and its expression for $J(x)$.
\end{proof}

\subsection{Examples in odd characteristic}

The spectra on either side of $rq^2$ describe how the defect depends
on the prescribed diameter. Within a fixed valuation class,
Corollary~\ref{cor:first} locates the first occurrence of those defects
arising from nonintegral coefficients. For $q=p^2$,
$k=3$, $e=2$, the first diameter giving defect one is
$\delta_*=q(q-p+1)$, with length $(q+1)(q-p+1)$. Defect zero occurs
at the same parameters by taking an integral sum of $q-p+1$ distinct
lines. In this square-field case the threshold also follows from
\cite[Corollary~3.5 and Remark~4.5]{lv}.

\begin{table}[!ht]
\centering
\caption{Three-dimensional AntiGriesmer codes at the smallest diameter of $p$-adic valuation $f$ attaining defect $f-1$, for $q=9$ and $q=27$.}\label{tab:odd}
\begin{tabular}{rrrrrl}
\hline
$q$ & $c$ & $x$ & $n$ & $\delta$ & Nonzero weights and frequencies \\
\hline
9 & 3 & 7 & 70 & 63 & $57^{(48)},\ 60^{(72)},\ 63^{(608)}$ \\
27 & 9 & 25 & 700 & 675 & $657^{(624)},\ 672^{(2106)},\ 675^{(16952)}$ \\
\hline
\end{tabular}
\end{table}
In both rows Corollary~\ref{cor:first} is applied with $k=3$ and $t=0$,
so the comparison is among diameters of valuation $e=f$. For example,
the identity generator matrix over $\F_9$ already gives defect one at
diameter three, whose $3$-adic valuation is one. In
Table~\ref{tab:odd} the parenthesized number counts words of the indicated
weight.
In Proposition~\ref{prop:tracefamily} the pairs $(qp^{j-1},N)$ are
$(9,6)$ and $(81,24)$, respectively. The two rows of
Table~\ref{tab:odd} follow from \eqref{eq:traceenumerator}, and their
nonzero frequencies sum to $q^3-1$. The second row attains denominator
nine at $f=3$, with $j=2$ outside the subfield range $j\mid f$.

Over $\F_{27}$, the distinction between the two complement bounds can
be seen at the same diameter $u=675=25q$. The trace multiset has
$\mu=16$, so its first Griesmer complement has parameters
\[
 [n,k,d]_{27}=[16v_3-700,\,3,\,16q^2-675]_{27}
             =[11412,3,10989]_{27}.
\]
The three positive weights are $10989$, $10992$, and $11007$.
Their common $3$-divisibility exponent is one and the defect is two.
For the entire spectrum, the integral and denominator-three constructions
in the introduction realize defects zero and one at the same
AntiGriesmer parameters $(n,\delta)=(700,675)$. Since $S_q(u)=25$,
Corollary~\ref{cor:planeG} gives all three defects at
$d=25q^2-675=17550$ and length $g_{27}(3,17550)=18225$.
\section{Projective plane codes and repeated columns}\label{sec:even}
\subsection{Projective realizations at diameters divisible by the field order}
The spectrum at a fixed diameter allows repeated projective columns.
To determine when the same parameters admit a projective code, view
the columns as a point set $S\subseteq\PG(2,q)$ and consider its
complement. A maximal arc of degree $D$ is a nonempty point set
meeting each line in either zero or $D$ points. Lines of these two
types are called external lines and secants, respectively. Maximal
arcs and their associated two-weight codes are classical
\cite{Denniston,DeWinterDingTonchev}.

\begin{theorem}\label{th:projectiveplane}
Let $2\le x<q$, put $\delta=qx$ and $D=q+1-x$. A point set
$S\subseteq\PG(2,q)$ generates a projective three-dimensional
AntiGriesmer code of diameter $\delta$ if and only if its complement
is a maximal arc of degree $D$. Such codes exist precisely when
$q=2^f$ and $D=2^a$ with $1\le a<f$. In this case every such code has
nonzero weights $\delta-D$ and $\delta$, and its defect is $f-a$.
\end{theorem}

\begin{proof}
For a projective AntiGriesmer code the length is
$|S|=a_q(3,qx)=x(q+1)$. Put $K=\PG(2,q)\setminus S$. Since the
simplex has $q^2$ points outside each line $H$,
\begin{equation}\label{eq:projectivearcweights}
 |K|=(q+1)D-q=1+(q+1)(D-1),\qquad
 w_H(S)=q^2-|K|+|K\cap H|.
\end{equation}
The condition $\max_H w_H(S)=qx$ gives $\max_H |K\cap H|=D$.
Fix $P\in K$. The $q+1$ lines through $P$ partition $K\setminus\{P\}$
into sets of size at most $D-1$. Since $|K|-1=(q+1)(D-1)$, each
set has exactly $D-1$ points. Applying this at every $P\in K$ shows
that every line meeting $K$ is a secant.

Conversely, for a maximal arc of degree $D$, counting on the lines
through one of its points gives the first equality in
\eqref{eq:projectivearcweights}. Its complement $S$ has $x(q+1)>q+1$
points and therefore spans the plane. An external point $P\in S$
lies on exactly $|K|/D$ secants, since these lines partition $K$.
As $|K|/D=q+1-q/D<q+1$, there are external lines as well as secants.
Equation~\eqref{eq:projectivearcweights} gives exactly the two weights
$qx-D$ and $qx$, and $|S|=a_q(3,qx)$.

The same pencil at $P\in S$ gives $D\mid |K|$, hence $D\mid q$.
Here $1<D<q$. In odd order, the nonexistence theorem of Ball, Blokhuis,
and Mazzocca \cite{BBM} rules out these maximal arcs. For $q=2^f$,
Denniston's construction \cite{Denniston} realizes every divisor
$D=2^a$ in this range. Now $x=q+1-2^a$ is odd, so
$\nu_2(qx)=f$ and $\nu_2(qx-2^a)=a$. Their difference is $f-a$.
\end{proof}

For example, at $\delta=q(q-1)$ in even order $q\ge4$, the only
projective defect is $f-1$ and the complementary arcs are hyperovals.
With repetitions allowed, Corollary~\ref{cor:opposite} gives all defects
$0,\ldots,f-1$ at this diameter. The two endpoints of the interval
$q\le\delta\le q^2$ are also simple. At $\delta=q$, a projective
column set of size $q+1$ must meet every line and hence is a line
\cite{BB}, which has rank two. At $\delta=q^2$, the only possibility
is the entire plane simplex by Proposition~\ref{prop:rigid}.

\subsection{Adding copies of a secant in even characteristic}
For $q=2^f$, repeating the points on one secant allows the valuation
of the diameter to vary while the arc degree controls the common
divisor of the weights.

\begin{lemma}\label{lem:arc}
Suppose that $0\le t<a\le f-1$. There is a full-length AntiGriesmer
code $C$ over $\F_{2^f}$ of dimension three with
\begin{equation}\label{eq:planepar}
 n=(q+1)(q-2^t),\qquad \delta=q(q-2^t),\qquad
 \nu_2(\delta)=f+t,\qquad s(C)=a.
\end{equation}
For a fixed field the diameter in this construction depends on $t$ alone.
\end{lemma}

\begin{proof}
Put $D=2^a$ and choose a Denniston maximal arc $K$ of degree $D$.
Counting the other points of $K$ on the $q+1$ lines through a point of
$K$ gives
\[
 |K|=1+(q+1)(D-1)=(q+1)D-q.
\]
Counting incident point--secant pairs, then subtracting from the number
of lines in the plane, gives
\[
 N_{\rm sec}=\frac{|K|(q+1)}{D},\qquad
 N_{\rm ext}=v_3-N_{\rm sec}=\frac{q(q+1-D)}{D}.
\]
There are at least two secants and one
external line in the range under consideration.

Fix a secant $L$. Start with one copy of each point outside $K$ and add
$b=D-1-2^t$ copies of each point of $L$, including the $D$ points of
$K\cap L$. Here $b\ge0$. The support spans the plane since even the
ordinary complement of $K$ has $(q+1)(q+1-D)>q+1$ points. The length is
\[
 n=(q+1)(q+1-D)+b(q+1)=(q+1)(q-2^t).
\]
To compute each weight, start with the $q^2$ points of the plane
simplex outside $H$. Deleting $K$ removes $|K|-|K\cap H|$ of them.
Each added copy of $L$ contributes $q$ points outside $H$ if $H\ne L$
and zero if $H=L$. Hence
\[
 w_H=q^2-|K|+|K\cap H|+bq\mathbf 1_{H\ne L}.
\]
Substituting $|K|=(q+1)D-q$ and $b=D-1-2^t$ gives

\begin{equation}\label{eq:arcweights}
 w_H=
 \begin{cases}
 \delta, & H\text{ is a secant distinct from }L,\\
 \delta-D, & H\text{ is external},\\
 \delta-bq, & H=L,
 \end{cases}
 \qquad \delta=q(q-2^t).
\end{equation}
Both of the first two cases occur. Since $0<\delta<q^2$,
\[
 a_q(3,\delta)=\delta+(q-2^t)=n.
\]
Moreover $q-2^t=2^t(2^{f-t}-1)$, giving $\nu_2(\delta)=f+t$.
Every weight in \eqref{eq:arcweights} is divisible by $D$. Since $a<f\le f+t$,
$\nu_2(\delta-D)=a$, so the common exponent is exactly $a$.
\end{proof}

The line coefficients give a direct link with Section~\ref{sec:geometry}.
For $x=q-2^t$ and $k=3$, \eqref{eq:coeffweight} and \eqref{eq:arcweights}
give $\rho_H=D/q$ on external lines, $\rho_L=b$ on the chosen secant, and
$\rho_H=0$ on all other secants. The least denominator is $q/D=2^{f-a}$.
At $a=t+1$ the defect is $f-1$, and $q(q-2^t)$ equals the first diameter
in Corollary~\ref{cor:first}. For $t=0$, $a=1$ the added secant
has coefficient $b=0$. This is the case in which the ordinary point
set already realizes the maximal defect.

At diameter $q(q-1)$ over $\F_{2^f}$ with $f\ge2$,
Lemma~\ref{lem:arc} gives all the positive defects $f-a$ by taking
$t=0$ and $1\le a\le f-1$. For defect zero one can start with
$q-1$ distinct points on the projective line. The two weights are
$q-1$ and $q-2$. The following lifting operation multiplies both
weights by $q$ and preserves the defect.

\begin{lemma}\label{lem:lift}
Let $C$ be a full-length AntiGriesmer code of dimension $j$, length $n$
and diameter $u$. There is a full-length AntiGriesmer code $C^+$ of
dimension $j+1$, diameter $qu$ and length $qu+n$. Its distinct nonzero
weights are precisely $q$ times those of $C$. In particular,
\[
 \vp(\delta(C^+))=\vp(u)+f,\qquad s(C^+)=s(C)+f.
\]
\end{lemma}

\begin{proof}
Use the $(1,c)$-lifting of \cite[Sec.~3.5.2]{DS} with vertex multiplicity
$c=qu-(q-1)n$. This integer is positive, since
\[
 n=a_q(j,u)\le u\sum_{i=0}^{j-1}q^{-i}
       =\frac{qu}{q-1}(1-q^{-j})<\frac{qu}{q-1}.
\]
Replace each generator column $g$ of $C$ by the $q$ columns
$\binom{g}{z}$, $z\in\F_q$. Append $c$ copies of the last unit vector.
The columns with $z=0$ span $\F_q^j\times\{0\}$, and the last unit
vector completes the span. For a message $(x,y)$ the weight is
\[
 \wt((x,y)G^+)=
 \begin{cases}
 q\wt(xG_C),&y=0,\\
 (q-1)n+c=qu,&y\ne0 .
 \end{cases}
\]
For $y\ne0$, $z=-xg/y$ is the unique zero in the block indexed by
$g$, and each appended coordinate is nonzero. For $y=0$ every entry
$xg$ is repeated $q$ times. Choosing $x$ with $\wt(xG_C)=u$ in the base code
shows that $qu$ already occurs in the $y=0$ case. Thus the distinct
nonzero weights are $qw$ with $w$ a nonzero weight of $C$, and their
valuations all increase by $f$. The corresponding length is
\[
 n(C^+)=qn+c=qu+n=qu+a_q(j,u)=a_q(j+1,qu).
\]
\end{proof}

Iteration of Lemma~\ref{lem:lift} preserves the defect while increasing
the dimension and multiplying the diameter by $q$ at each step. One
lift already illustrates the distinction between the defect and the full
weight distribution.

\subsection{Examples realizing the three defects over \texorpdfstring{$\F_8$}{F8}}
Table~\ref{tab:q8} gives one code for each attainable defect at length
$54$, dimension three and diameter $48$ over $\F_8$. Each entry $A_w$
is the number of words of weight $w$.

\begin{table}[!ht]
\centering
\caption{One weight distribution for each defect at length $54$, dimension $3$ and diameter $48$ over $\F_8$.}\label{tab:q8}
\begin{tabular}{lrrrrrr}
\hline
Construction & $A_{32}$ & $A_{40}$ & $A_{44}$ & $A_{48}$ & $s(C)$ & Defect\\
\hline
Lift of three doubled points &21&0&0&490&4&0\\
Lift of six distinct points &0&42&0&469&3&1\\
Arc complement with a secant &0&7&70&434&2&2\\
\hline
\end{tabular}
\end{table}

For a lift of a dimension-$j$ code $C$ of diameter $u$,
Lemma~\ref{lem:lift} gives
\[
 A_{qw}(C^+)=A_w(C)+(q-1)q^j\mathbf 1_{w=u}
 \qquad(w>0,\ A_w(C)>0).
\]
For the first two rows $j=2$, $u=6$ and the added term is $448$.
A base point of multiplicity $h$ accounts for seven messages of
weight $6-h$. For the third row take $(t,a)=(1,2)$ in
Lemma~\ref{lem:arc}. The degree-four arc has $63$ secants and ten
external lines. The distinguished secant gives weight $40$, the
external lines give $44$, and the other $62$ secants give $48$.
A projective realization at $x=6$ would require a complementary
maximal arc of degree $q+1-x=3$. Since $3\nmid 8$,
Theorem~\ref{th:projectiveplane} excludes such a realization.
The degree-four arc used in the third row supplies a code with repeated columns. Complementing the three displayed codes in six plane simplices
also gives all three defects at length $384$ and minimum distance $336$,
in agreement with Corollary~\ref{cor:planeG}.

\subsection{The quaternary Hermitian threshold}

Over $\F_4$, a linear code is Hermitian self-orthogonal precisely when
all its weights are even. Indeed $H(x,y)=\sum_i x_i y_i^2$ satisfies
$H(x,x)=\wt(x)\bmod 2$. If all weights are even, expanding
$H(x+\alpha y,x+\alpha y)=0$ for all $\alpha\in\F_4$ gives
$\Tr_{\F_4/\F_2}(\alpha^2 H(x,y))=0$. Nondegeneracy of the trace
pairing gives $H(x,y)=0$, and the converse follows by taking $y=x$.

For a full-length quaternary AntiGriesmer code,
Corollary~\ref{cor:bound} shows that $4\mid\delta$ guarantees
Hermitian self-orthogonality. At $\nu_2(\delta)=1$,
Theorem~\ref{th:main}\textup{(ii)} supplies, in every dimension
$k\ge2$, pairs at the same length and diameter with exponents one
and zero. The first member of each pair is Hermitian self-orthogonal,
while the second contains a word of odd weight.

\subsection{Repeated columns at the first diameter in odd characteristic}
Suppose $p$ is odd, $0\le t\le f-2$ and $1\le j\le f-1-t$. In dimension
three, Corollary~\ref{cor:first} gives the first diameter of valuation
$f+t$ attaining defect $t+j$ as $\delta_*=qx_*$, with
\[
 x_*=q-p^{f-j}+p^t,\qquad 2\le x_*<q .
\]
The upper inequality follows from $f-j>t$, and the lower from
$p^{f-j}\le q/p$. By Theorem~\ref{th:projectiveplane}, every three-dimensional
full-length AntiGriesmer code at this diameter has repeated projective
columns, regardless of its defect. In particular, the parameters $(n,k,\delta)=(700,3,675)$ over
$\F_{27}$ have $x_*=25$ and $D=3$. They admit all three defects, yet a
projective realization would require a maximal arc of degree three in
$\PG(2,27)$.

\section{Conclusion}
For each extremal valuation below $f(k-1)$,
Theorem~\ref{th:main} gives infinitely many choices of a single
extremal weight at which every allowed defect occurs. Other extremal
weights of the same valuation can admit fewer defects. In the plane, the least denominator of
the rational line coefficients gives the first diameter of valuation
$f+t$ realizing defect $t+j$, for $0\le t\le f-2$ and
$1\le j\le f-1-t$. Corollary~\ref{cor:planeG} transfers the plane
classification to each residue class of sufficiently large Griesmer
minimum distances. Requiring distinct projective columns imposes the
additional maximal-arc criterion of Theorem~\ref{th:projectiveplane}.

Two parameter questions remain. The first concerns intermediate
base-$q$ digits in higher dimensions. In dimension four, consider
$\delta=rq^3+xq^2+yq$ with $r\ge1$, $0\le x<q$ and $1\le y<q$.
After removing $r$ copies of the four-dimensional simplex, the residual
multiset has size $xv_3+yv_2$ and maximum outside weight $xq^2+yq$.
For comparison, at $\delta=yq$ with $q=p^2$, $p\ge11$ and
$1\le y\le(q-1)/4$, the column multiset has size $y(q+1)$, meets
every plane in at least $y$ points, and must span $\PG(3,q)$.
Storme's decomposition into lines and Baer subgeometries
\cite[Th.~3.4]{Storme} applies in this latter range. With $r\ge1$
the simplex already supplies full rank, and a positive digit $x$ also
changes the intersection parameters. The fixed-diameter spectrum in
this wider range remains to be determined in general. For diameters
below $q^{k-2}$ with a nonzero last digit, the rank of the support
can likewise restrict the attainable defects.

The second question concerns the onset of \eqref{eq:stable}. The bound
$R\ge S_q(u)$ accommodates every residual multiset. For the plane trace multiset,
Corollary~\ref{cor:tracecomplement} gives the exact multiplier
$\mu=x_0-q/p$. More generally, let $\mathcal M_k(u;h)$ consist of
the multisets in $\mathcal M_k(u)$ realizing defect $h$, as in the
proof of Theorem~\ref{th:stable}. For $0<u<q^{k-1}$ the first
$R\ge1$ giving the full spectrum is
\[
 \max_{h:\,\mathcal M_k(u;h)\ne\varnothing}
 \ \min_{M\in\mathcal M_k(u;h)}\ \max_{P}M(P).
\]
Indeed, a representative $M$ is available in the Griesmer complement
exactly when its largest point multiplicity is at most $R$. In dimension two this expression reduces to $p^{\vp(u)}$:
for $d=Rq-u$ one has $\lceil d/q\rceil=R$, and
Theorem~\ref{th:griesmerline} then supplies all exponents precisely
when $R\ge p^{\vp(u)}$. Corollary~\ref{cor:sharpR} uses a shifted
multiplier for its particular progression. The corresponding thresholds
in higher dimensions remain open in general.

\appendix
\section{Prime-to-characteristic weight divisors}\label{app:repeat}
The main theorems track powers of the characteristic. For a divisor
coprime to $p$, the corresponding operation on the columns is coordinate
repetition. The floors in the upper length bound give a precise criterion
for the repeated code to remain extremal.

\begin{proposition}\label{prop:repeat}
Suppose that a positive integer $b$ divides every weight of a full-length AntiGriesmer
code $C$ and $\gcd(b,p)=1$. Then $C$ is monomially equivalent to the
$b$-fold coordinate repetition of a full-length AntiGriesmer code $C_0$.
Conversely, for any full-length AntiGriesmer code $C_0$ of dimension $k$
and diameter $u$, and any integer $b\ge1$, its $b$-fold repetition is AntiGriesmer if and
only if
\begin{equation}\label{eq:repeat}
 b(u\bmod q^i)<q^i\qquad (1\le i<k).
\end{equation}
Here $u\bmod q^i$ is the least nonnegative remainder.
\end{proposition}

\begin{proof}
Write $k=\dim C$. By Ward's repetition theorem \cite[Th.~1]{Ward81},
the coprimality of $b$ and $p$ gives a full-length code $C_0$ such that
each of its coordinates occurs $b$ times in $C$, up to monomial
equivalence. Repetition is injective, so $\dim C_0=k$,
$n(C)=b n(C_0)$ and $\delta(C)=bu$, where $u=\delta(C_0)$.

To determine when the upper bound survives repetition, write
$u=q^i t_i+r_i$ with $0\le r_i<q^i$ for $0\le i<k$. Then
\[
 \left\lfloor\frac{bu}{q^i}\right\rfloor
  =b\left\lfloor\frac{u}{q^i}\right\rfloor
    +\left\lfloor\frac{br_i}{q^i}\right\rfloor .
\]
Using the length and diameter identities, the excess over the
repeated length splits into two nonnegative terms,
\[
 a_q(k,bu)-n(C)
 =b\bigl(a_q(k,u)-n(C_0)\bigr)
    +\sum_{i=1}^{k-1}\left\lfloor\frac{br_i}{q^i}\right\rfloor .
\]
Here $r_0=0$, and the first term is nonnegative by \eqref{eq:bounds}.
If $C$ is AntiGriesmer, the left side is zero, so $C_0$ is
AntiGriesmer. Conversely, starting with any full-length AntiGriesmer
$C_0$ and any $b\ge1$, the first term vanishes. Its repetition is
AntiGriesmer exactly when $br_i<q^i$ for every $1\le i<k$, which
is \eqref{eq:repeat}.
\end{proof}

\medskip

\noindent\textbf{Declaration of competing interest}

\medskip

There are  no conflict of interests involved.

\medskip

\medskip

\noindent\textbf{Data availability}

\medskip

No data was used for the research described in the article.

\end{document}